\documentclass[a4paper,11pt]{article}
\usepackage{pos}

\usepackage{bm}

\usepackage{siunitx}
\usepackage{braket}

\usepackage{subcaption}

\newcommand{\nonsymerr}[3]{#1^{#2}_{#3}}

\title{Continuum and chiral extrapolations in the lattice calculation of the inclusive $D_s$-meson semileptonic decays}
\ShortTitle{Inclusive $D_s$ decays - continuum and chiral extrapolation}

\author*[a]{Ryan Kellermann}
\author[b]{Alessandro Barone}
\author[c,d]{Ahmed Elgaziari}
\author[a,e]{Shoji Hashimoto}
\author[a,f]{Zhi Hu}
\author[a,e]{Takashi Kaneko}
\author[c,d,g]{Andreas J\"uttner}

\affiliation[a]{High Energy Accelerator Research Organization (KEK), Ibaraki 305-0801, Japan}

\affiliation[b]{PRISMA++ Cluster of Excellence \& Institut f\"ur Kernphysik, Johannes-Gutenberg-Universit\"at Mainz, D-55099 Mainz, Germany}

\affiliation[c]{School of Physics and Astronomy, University of Southampton, Southampton SO17 1BJ, UK}

\affiliation[d]{STAG Research Center, University of Southampton, Southampton SO17 1BJ, UK}

\affiliation[e]{School of High Energy Accelerator Science, SOKENDAI (The Graduate University for Advanced Studies), Ibaraki 305-0801, Japan}

\affiliation[f]{RIKEN Center for Computational Science (R-CCS), Kobe 650-0047, Japan}

\affiliation[g]{CERN, Theoretical Physics Department, Geneva, Switzerland}

\emailAdd{kelry@post.kek.jp}

\abstract{We report on the progress in the calculation of the inclusive semileptonic decay of the $D_s$ meson on the lattice. The $D_s \rightarrow X_s\ell\nu_\ell$ process is simulated with M\"obius domain-wall charm and strange quarks, whose masses are approximately tuned to their physical values, and we cover the whole kinematical region. The focus of this work is to present our strategy for extrapolating our results towards the physical pion mass and continuum limit, respectively, and present a determination of the total inclusive decay rate with all systematics accounted for. Moreover, we briefly review how important systematics, especially those associated with our choice of approximation of the energy integral, are estimated.}

\FullConference{The 43rd International Symposium on Lattice Field Theory (Lattice 2026)\\
 26 July - 1 August 2026\\
University of Maryland, College Park, MD, US\\}

\begin{document}

\begin{flushright}
 KEK-CP-0414\hspace{1em}CERN-TH-2026-340
\end{flushright}

\maketitle


\section{Introduction}

We report on our work to calculate the inclusive semileptonic decay rate of the $D_s$-meson with an emphasis on our progress in performing the continuum and chiral extrapolations. We define a global fitting strategy using the data from all ensembles as input. Combined with our previous work in \cite{Kellermann:2025pzt} we present results for the total decay rate with all systematics accounted for. For more details on the analysis strategy employed to analyze inclusive semileptonic decay rates in lattice QCD, we refer to \cite{Gambino:2022dvu, Hansen:2017mnd, Bulava:2021fre}. In particular, \cite{Barone:2023tbl} presents a comparison between the Chebyshev \cite{Barata:1990rn, Gambino:2020crt} and Hansen-Lupo-Tantalo (HLT) \cite{Hansen:2019idp} approaches to approximate the kernel function in the energy integral.

The remainder of this paper is structured as follows. We present a brief review of the inclusive semileptonic decay on the lattice in Sec.~\ref{sec:InclusiveLattice}. In Sec.~\ref{sec:SystematicError} we review the systematic error associated with the truncation of the Chebyshev approximation at finite polynomial order. This is followed by the discussion of the fitting strategy for the continuum and chiral extrapolations in Sec.~\ref{sec:CotinnnumChiral}. We then proceed to present our determination of the total inclusive rate in Sec.~\ref{sec:InclusiveRate}. Finally, Sec.~\ref{sec:Conclusion} contains our conclusions.

\section{Inclusive semileptonic decays on the lattice}
\label{sec:InclusiveLattice}

We present a brief review of the key concepts in treating inclusive semileptonic decays on the lattice necessary for this work. We refer to \cite{Barone:2023tbl, Kellermann:2025pzt} for a more complete discussion.

We begin by defining the total decay rate of the inclusive semileptonic decay as
\begin{align}
    \Gamma \sim \int_0^{\pmb{q}^2_{\text{max}}} d\pmb{q}^2 \sqrt{\pmb{q}^2} \sum_{l=0}^{2} \bar{X}^{(l)}(\pmb{q}^2) \label{equ:IntegrandTotalRate} \, ,
\end{align}
where the integral over the hadronic final-state energy $\omega$ is contained in $\bar{X}^{(l)}(\pmb{q}^2)$
\begin{align}
  \begin{split}
    \bar{X}^{(l)}(\pmb{q}^2) &= \int_{\omega_{\text{min}}}^{\omega_{\text{max}}} d\omega\, W^{\mu\nu}(\pmb{q}, \omega) k_{\mu\nu}^{(l)}(\pmb{q}, \omega) \\
    &= \int_{\omega_{0}}^{\infty} d\omega\, W^{\mu\nu}(\pmb{q}, \omega) K_{\mu\nu}^{(l)}(\pmb{q}, \omega) \, .
    \label{equ:ContinuumExpression}
  \end{split}
\end{align}
Here, $W^{\mu\nu}(\pmb{q},\omega)$ is the hadronic tensor and $k_{\mu\nu}^{(l)}(\pmb{q}, \omega)$ is a kinematical factor that depends only on the three-momentum $\pmb{q}$ and energy $\omega$ of the hadronic final-state. We shift the integration limits $\omega_{\text{min}} \rightarrow \omega_0$ and $\omega_{\text{max}} \rightarrow \infty$ in the second line, and introduce a step function $\theta(\omega_{\text{max}} - \omega)$ to impose the energy upper limit. For the lower limit, as there are no states below the lowest-lying energy state $\omega_{\text{min}}$, it can be freely chosen in $0 \leq \omega_0 \leq \omega_{\text{min}}$. We absorb the step function into the 
\textit{kernel function} $K_{\mu\nu}^{(l)}(\pmb{q}, \omega) = k_{\mu\nu}^{(l)}(\pmb{q}, \omega) \theta(\omega_{\text{max}} - \omega)$, which is defined as
\begin{align}
   K^{(l)}_{\mu\nu, \sigma}(\pmb{q},\omega) = e^{2\omega t_0} \sqrt{\pmb{q}^2}^{2-l} (m_{D_s} - \omega)^l \theta_{\sigma}(m_{D_s} - \sqrt{\pmb{q}^2} - \omega) \, .
   \label{equ:KernelFunction}
\end{align}
We replaced the sharp cut of the Heaviside function with a smooth one employing a sigmoid function with smearing width $\sigma$. The parameter $t_0$ is introduced to avoid the contact term, which receives contributions from the opposite time ordering corresponding to unphysical states. 

The relation between the hadronic tensor and a four-point correlation function $C_{\mu\nu}(\pmb{q}, t)$ is given by a Laplace transformation
\begin{align}
  \begin{split}
    C_{\mu\nu}(\pmb{q},t) &= \int_0^\infty d\omega \frac{1}{2M_{D_s}} \braket{D_s|\tilde{J}_\mu^\dagger(\pmb{q},0) \delta(\hat{H} -\omega) \tilde{J}_\nu(\pmb{q},0)|D_s} e^{-\omega t} \\
    &= \int_0^\infty d\omega W_{\mu\nu} (\pmb{q}, \omega) e^{-\omega t} \, ,
  \end{split}
  \label{equ:SpectralRepresentation}
\end{align}
where $\tilde{J}^{\nu}(\pmb{q}, 0)$ are the Fourier transformed $V-A$ currents. The expression above corresponds to the spectral representation of $C_{\mu\nu}(\pmb{q}, t)$. A comparison between Eqs.~\eqref{equ:ContinuumExpression} and~\eqref{equ:SpectralRepresentation} shows that lattice correlators can be used to construct an approximation for $\bar{X}^{(l)}(\pmb{q}^2)$, provided there exists a suitable polynomial approximation of the kernel in terms of a polynomial of $\exp(-a\omega)$ (where $a$ is set to one for simplicity). Thereby, the challenge of calculating the inclusive decay rate is reduced to one in which an appropriate polynomial approximation of the kernel function $K^{(l)}_{\mu\nu, \sigma}(\pmb{q},\omega)$ has to be found.

Our method of choice is the Chebyshev polynomial approach \cite{Barata:1990rn, Gambino:2020crt, Bailas:2020qmv}. The kernel function can then be expressed in terms of shifted Chebyshev polynomials $\tilde{T}_j(x)$ with $x = e^{-\omega}$ as
\begin{align}
  \begin{split}
    \braket{K_\sigma^{(l)}}_{\mu\nu} &= \frac{1}{2} \tilde{c}_{\mu\nu,0}^{(l)} \braket{\tilde{T}_0}_{\mu\nu} + \sum_{k=1}^{N} \tilde{c}_{\mu\nu,k}^{(l)} \braket{\tilde{T}_k}_{\mu\nu} \, .
  \end{split}
  \label{equ:KernelApproxCHebyshevMatrix}
\end{align}
Here, $\tilde{c}_{\mu\nu, k}^{(l)}$ are analytically known coefficients and $\braket{\tilde{T}_k}$ are referred to as \textit{Chebyshev matrix elements}, satisfying the condition $|\braket{\tilde{T}_k(\bm{q})}_{\mu\nu}| \leq 1$. We use the notation $\braket{\cdot} \equiv \braket{\psi^\mu|\cdot|\psi^\nu}/\braket{\psi^\mu|\psi^\nu}$, where $\ket{\psi^{\nu}(\pmb{q})} = e^{-\hat{H} t_0} \tilde{J}^{\nu}(\pmb{q}, 0) \ket{D_s} / \sqrt{2M_{D_s}}$. For simplicity, we skip the indices $\mu, \nu$ in the following.

\section{Truncation errors in the Chebyshev approximation of the kernel function}
\label{sec:SystematicError}
We now address one of the major systematic uncertainties that needs to be understood in the analysis of the inclusive decays, {\it i.e.} the truncation error from the finite polynomial order in the Chebyshev approximation.

In \cite{Kellermann:2025pzt} we concluded that, in order to keep the systematic errors under control, the smearing $\sigma$ of the kernel function needs to be chosen such that it is not too small when compared to $1/N$, with $N$ the polynomial order of the Chebyshev approximation. This motivated us to set $\sigma= 1/N$. Consequently, infinitely large polynomial orders would be required to resolve the discontinuity of the Heaviside function, which is not only impractical to implement, but also the polynomial order itself is limited by the number of time slices $t$ in our correlators.
We therefore discussed two ways how higher order terms in the Chebyshev approximation can be estimated by either using a mathematical bound on the errors based on properties of the Chebyshev matrix elements, {\it i.e.} assuming that above a threshold $k > N_{\text{Cut}}$ they are distributed according to $\tilde{T}_{k} = \tilde{T}^{\mathbb{Z}_2}_{k}$, where $\tilde{T}^{\mathbb{Z}_2}_{k}$ takes values only at $\pm 1$. Otherwise, we assume a uniform distribution for the unknown Chebyshev matrix elements with the error estimate given by $\sigma_{\bar{K}, U} = \sqrt{1/3 \sum_{k=N_{\text{Cut}}+1}^{N} |\tilde{c}_k(\bm{q};\sigma)|^2}$ from the standard deviation of the uniform distribution.
For the latter we found that it allows for a proper estimate of truncation errors in most cases, although some critical cases remain, {\it i.e.} when the ground--state becomes the dominant contribution near maximal recoil where the kernel function becomes more singular, as the upper limit of the $\omega$ integral decreases as $\omega_{\text{max}} = m_{D_s} -\sqrt{\bm{q}^2}$, and the phase space does not allow for excited--states to enter. But knowing that the ground--state is known precisely, and can be obtained without relying on the Chebyshev approximation, we can subtract it from the four-point function and treat it as exact under the energy integral, and hence no associated error is assumed. The higher order terms then need only be calculated for the remaining excited--state contributions which are small in comparison. We remark that even in these critical situations discussed here the bound will cover the correct result, although the errors become unrealistically large.

\begin{figure}[tbp]
    \centering
    \includegraphics[width=.55\textwidth]{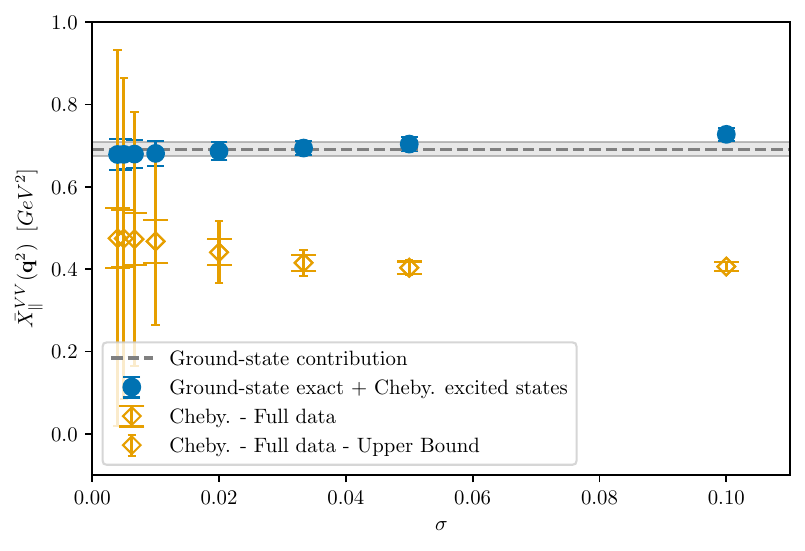}
    \caption{$\bar{X}^{VV}_{\parallel}(\bm{q}^2)$ at $\bm{q} = (1,1,1)$ as a function of the smearing $\sigma$ of the kernel function. We compare the dependence for the case where the ground--state is treated as exact (filled symbols) and where the Chebyshev approximation is applied on the full data set (empty symbols). For the latter we compare the errors obtained from the uniform distribution (inner error bars) and from imposing the mathematical bound (outer error bars).}
    \label{fig:XVVParallelSmearingDependence}
\end{figure}

In Fig.~\ref{fig:XVVParallelSmearingDependence} we show a comparison between results where the ground--state has been subtracted, and where the full data set has been used. 
For the latter we compare both error estimates discussed above. We see that for the full data set the central values shift as a function of the smearing but never reach the expected ground--state contribution (horizontal band in the plot). And while the error estimate from the mathematical bound covers the ground--state, the error is too large to make any phenomenologically relevant predictions. The stability of the results where the ground--state is removed indicates that we are in a scenario where the inclusive rate is saturated by its ground--state contribution.

\section{Continuum and chiral extrapolations}
\label{sec:CotinnnumChiral}
In \cite{Kellermann:2025pzt} we used ensembles from the JLQCD collaboration at a single lattice spacing and pion mass. In order to perform the extrapolations to the physical pion mass and continuum limit we include additional ensembles for which details are summarized in Tab.~\ref{tab:GaugeEnsembles}. 
We refer to \cite{Kellermann:2026sgp} and references therein for additional information.
{
\setlength{\tabcolsep}{3pt}
\begin{table}[tbp]
  \begin{tabular}{l|c c c c c c}
    Lattice parameters/ID & $a m_{ud}$ & $a m_{s}$ & $M_{\pi}$ [MeV] & $T/a$ & $N_{\text{Conf}}$ & $N_{t_{\text{src}}}$ \\
  \hline
  $\beta=4.17$, $a^{-1}=\SI{2.453(1)}{\giga\electronvolt}$, $32^3 \times 64 \times 12$ & & & & & & \\ 
   C-$ud3$-$s$a & 0.0070 & 0.0400 & $\num{309(1)}$ & 28 & 100 & 2 \\
   C-$ud4$-$s$a & 0.0120 & 0.0400 & $\num{399(1)}$ & 28 & 100 & 2 \\
   C-$ud5$-$s$a & 0.0190 & 0.0400 & $\num{499(1)}$ & 28 & 100 & 2 \\
  \hline
  $\beta=4.17$, $a^{-1}=\SI{2.453(1)}{\giga\electronvolt}$, $48^3 \times 96 \times 12$ & & & & & & \\  
  C-$ud2$-$s$a-L & 0.0035 & 0.0400 & $\num{226(1)}$ & 42 & 100 & 4 \\
  \hline
  $\beta=4.35$, $a^{-1}=\SI{3.61(1)}{\giga\electronvolt}$, $48^3 \times 96 \times 8$ & & & & & & \\  
  M-$ud3$-$s$a & 0.0042 & 0.0250 & $\num{300(1)}$ & 42 & 50 & 8  \\
  \hline
  \end{tabular}
  \caption{Simulation parameters. We use the notation $N_s^3 \times N_t \times N_5$ for the five dimensional lattice. Quark masses are the bare values in lattice units.}
  \label{tab:GaugeEnsembles}
\end{table}
}

The continuum and chiral extrapolations are performed using a global fit simultaneously parameterizing the  $\bm{q}^2$, $m_{\pi}^2$ and $a^2$ dependencies. We decompose $\bar{X}(\bm{q}^2)$ into different channels distinguished by longitudinal and transverse components of the vector (VV) and axial-vector (AA) current insertions. The fit prescription is given by
\begin{align}
	\bar{X}^{\mathcal{J}}_{\mathcal{P}}(\bm{q}^2, m_\pi^2, a^2) = \left(\sum_{i=0}^{N_p} c_{i} (\bm{q}^2)^i\right) \times \left(1 + \tilde{c}_{m_\pi}\left(\frac{m_\pi}{\Lambda_c}\right)^2\right) \times \left(1 + \tilde{c}_{a} \left(a\Lambda_c\right)^2\right) \times \left(1 + \tilde{c}_{a\bm{q}} (a\bm{q})^2\right)  \, ,
        \label{equ:ExtrapolationFit}
\end{align}
where the inserted currents, $VV$ or $AA$, and their projections are defined by  $\mathcal{J}$ and $\mathcal{P}$, respectively. The coefficients $c_i$ have dimension $(\si{\giga\electronvolt}^{1-i})^2$, and we introduce a mass scale $\Lambda_c$ so that the coefficients $\tilde{c}_{m_\pi}$, $\tilde{c}_{a}$ and $\tilde{c}_{a\bm{q}}$ are dimensionless. We choose $\Lambda_c = \SI{0.7}{\giga\electronvolt}$. 

We estimate systematic uncertainties by using several variations of the fit \eqref{equ:ExtrapolationFit}, and define the largest spread in central values between \eqref{equ:ExtrapolationFit} and the different ansatz as the systematic error. The different fit variations are discussed in \cite{Kellermann:2026sgp}.

\begin{figure}[tbp]
    \centering
    \includegraphics[width=.8\textwidth]{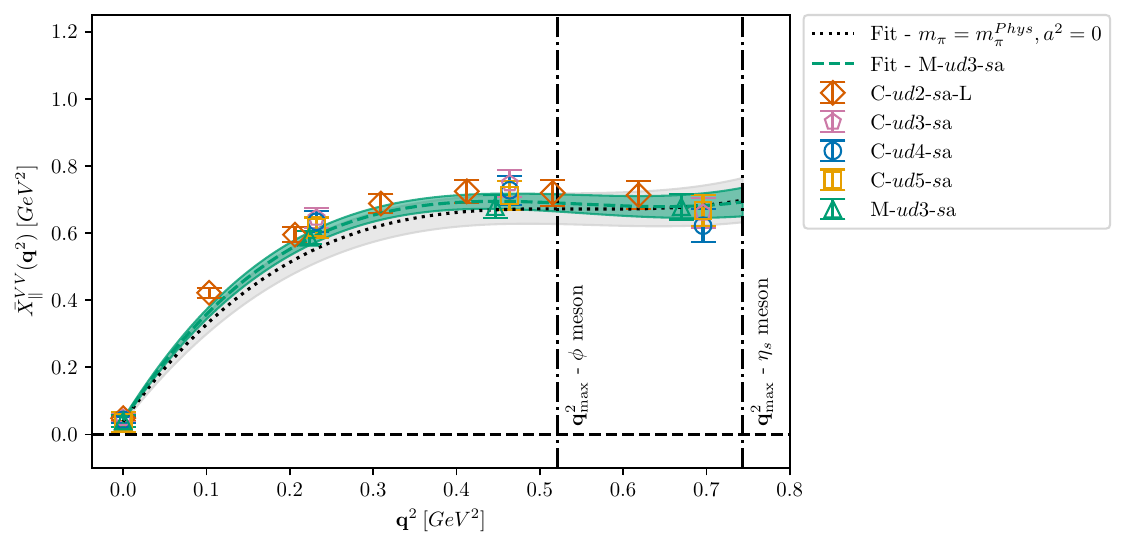}
    \caption{$\bar{X}^{VV}_{\parallel}(\bm{q}^2)$ for all ensembles that enter the fit at all values of $\bm{q}^2$. 
    The dashed line represents the fit result to the ensemble ''M-$ud$3-$s$a'', while the dotted line is extrapolated to the physical-pion-mass and the continuum limit, {\it i.e.} $m_\pi^2 = \left(m_\pi^{\text{Phys}}\right)^2$ and $a^2=0$.}
    \label{fig:XVVParallelFitComparisonPhysiclaPoint}
\end{figure}

For the sake of brevity we will only discuss the application of the analysis on the dominant contribution, {\it i.e.} $\bar{X}^{VV}_{\parallel}(\bm{q}^2)$, and refer to \cite{Kellermann:2026sgp} for a discussion on other channels. The result of the fit to the lattice data for $\bar{X}^{VV}_{\parallel}(\bm{q}^2)$ is shown in Fig.~\ref{fig:XVVParallelFitComparisonPhysiclaPoint}, where we show the data points for individual ensembles.
The plot shows that there exists a slight mismatch between the $\bm{q}^2$ values between different $\beta$. We include the fit results to the ensemble M-$ud$3-$s$a (triangles) by the dashed line, to verify that the fit indeed describes the data. The remaining data points are also covered by the fit ansatz. The dotted line shows the fit result extrapolated to the continuum and physical pion mass, {\it i.e.} $m_\pi^2 = \left(m_\pi^{\text{Phys}}\right)^2$ and $a^2=0$.

\begin{figure}[tbp]
    \centering
    \begin{subfigure}{0.49\textwidth}
        \centering
        \includegraphics[width=\textwidth]{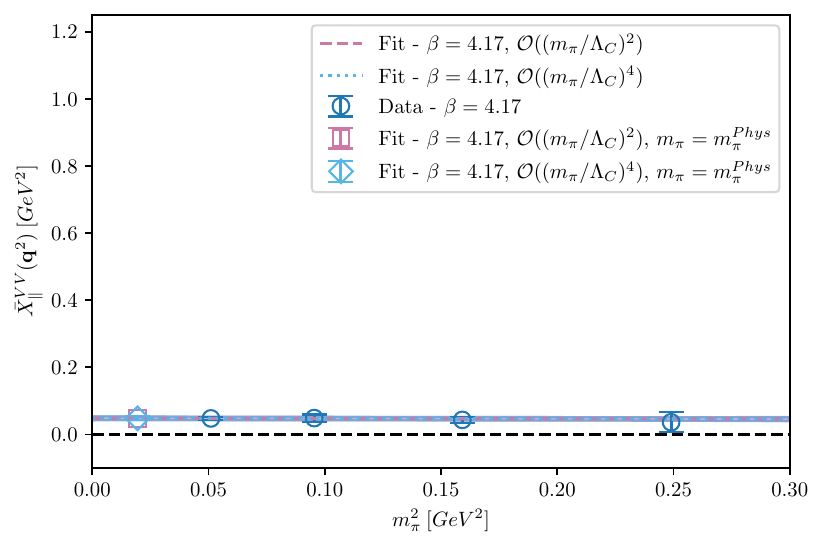}
    \end{subfigure}
    \begin{subfigure}{0.49\textwidth}
    \centering
        \includegraphics[width=\textwidth]{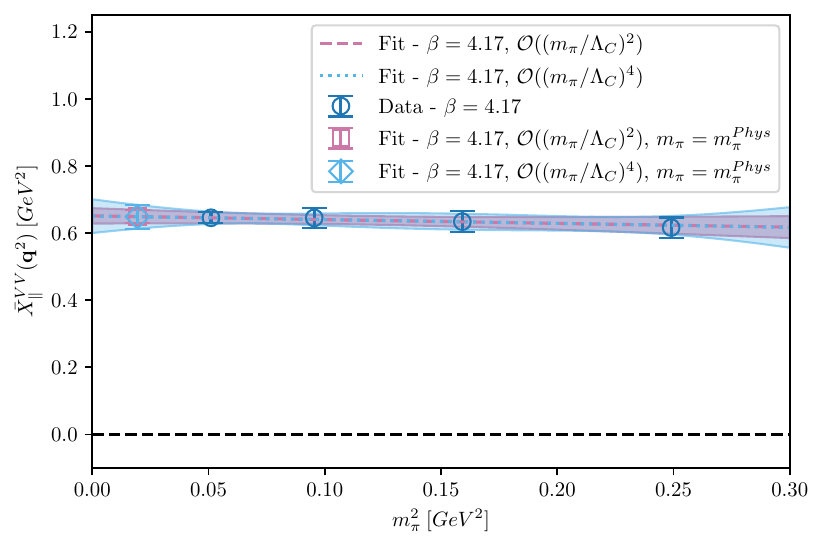}
    \end{subfigure}

    \begin{subfigure}{0.49\textwidth}
        \includegraphics[width=\textwidth]{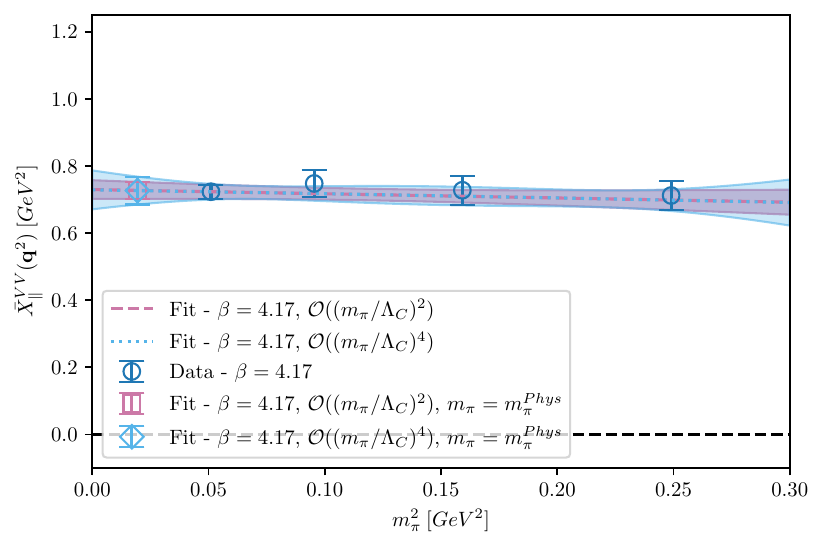}
    \end{subfigure}
    \begin{subfigure}{0.49\textwidth}
        \includegraphics[width=\textwidth]{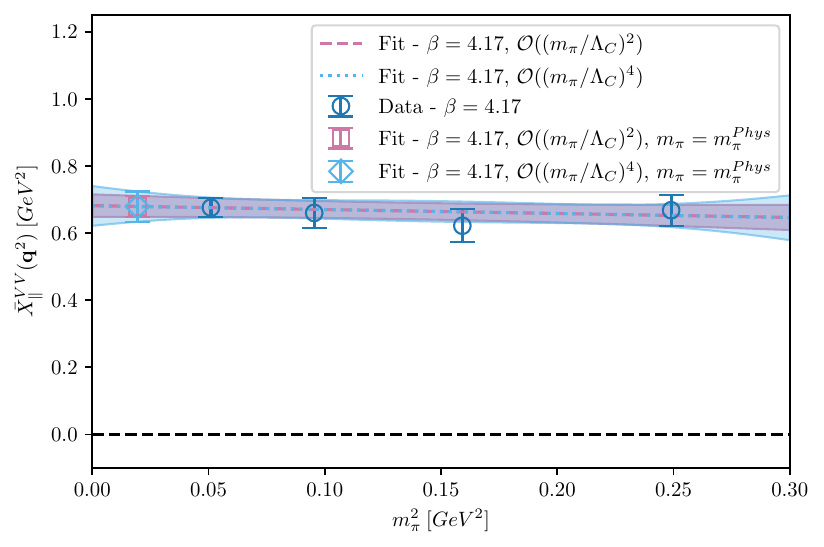}
    \end{subfigure}
    \caption{Pion-mass dependence for $\bar{X}_\parallel^{VV}(\bm{q}^2)$ at $\beta=4.17$ for each value of $\bm{q}$. The inserted momentum is from $\bm{q} = (0,0,0)$ (top left) to $\bm{q} = (1,1,1)$ (bottom right). Blue circles represent the data points for different ensembles. The data point for the ensemble ''C-$ud$2-$s$a-L'' is obtained from the fit interpolated to the same physical value of $\bm{q}$ as the other ensembles. The magenta squares and blue diamonds are the extrapolated values from the fit including terms up to $\mathcal{O}((m_\pi/\Lambda_C)^2)$ and $\mathcal{O}((m_\pi/\Lambda_C)^4)$, respectively.
    }
  	\label{fig:PionMassDependence}
\end{figure}

\begin{figure}[tbp]
    \centering
    \begin{subfigure}{0.49\textwidth}
        \centering
        \includegraphics[width=\textwidth]{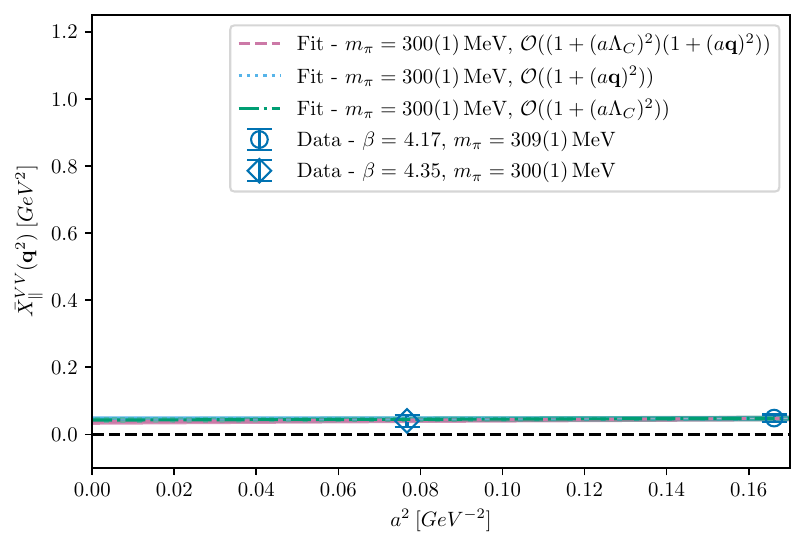}
    \end{subfigure}
    \begin{subfigure}{0.49\textwidth}
    \centering
        \includegraphics[width=\textwidth]{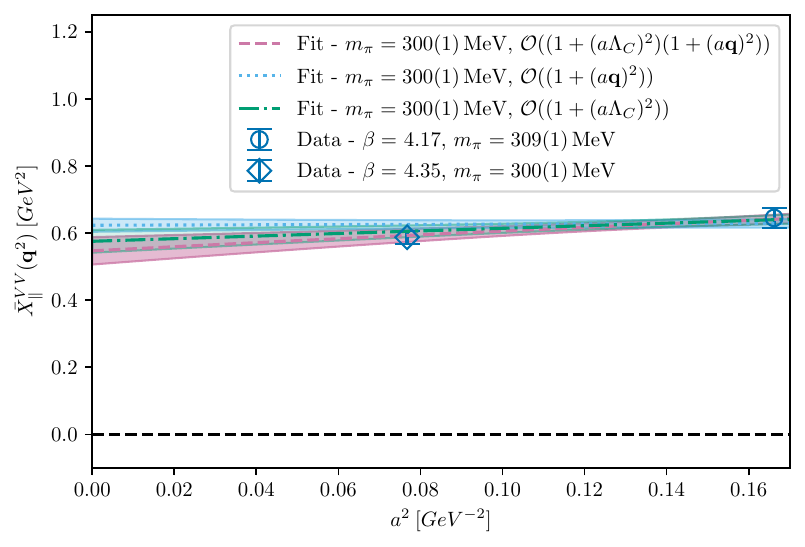}
    \end{subfigure}

    \begin{subfigure}{0.49\textwidth}
        \includegraphics[width=\textwidth]{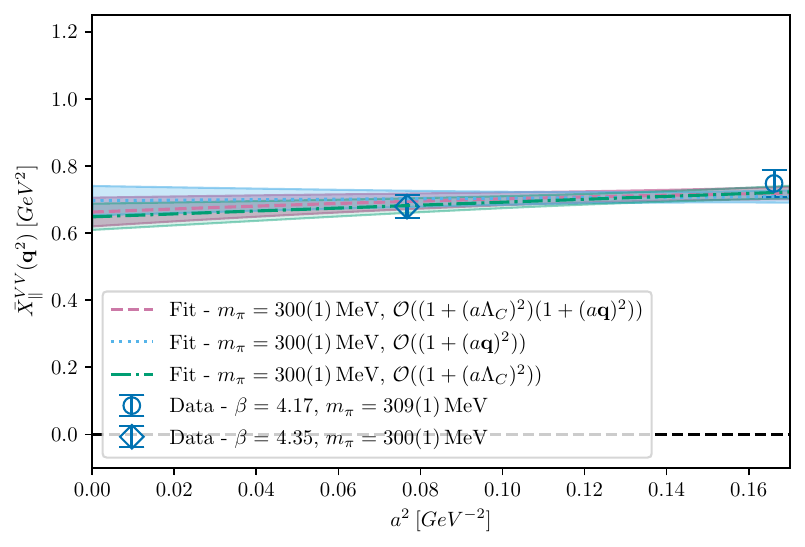}
    \end{subfigure}
    \begin{subfigure}{0.49\textwidth}
        \includegraphics[width=\textwidth]{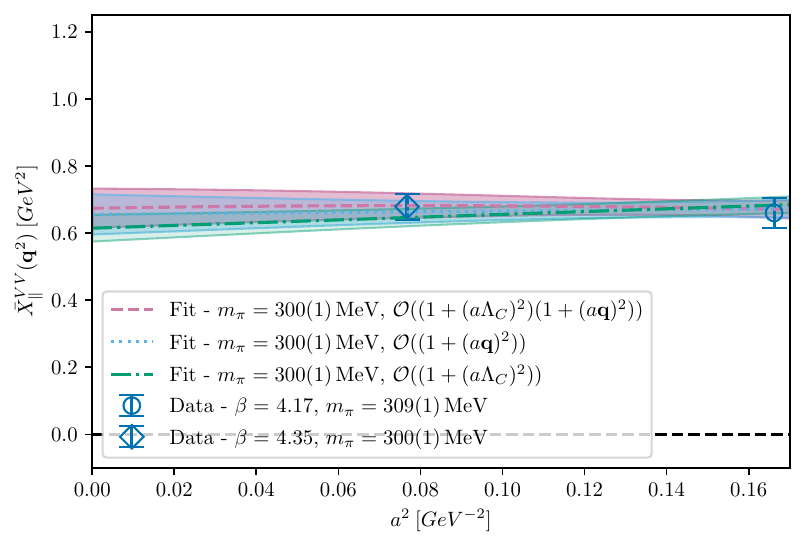}
    \end{subfigure}
    \caption{Lattice-spacing dependence of our ensembles for each value of $\bm{q}$ used in our simulations. We use the ordering starting from the top left with $\bm{q} = (0,0,0)$ and ending in the bottom right with $\bm{q} = (1,1,1)$. We show the data points which correspond to roughly the same physical pion mass in our simulations, $\beta=4.35$ with $m_\pi=\SI{300(1)}{\mega\electronvolt}$ and $\beta=4.17$ with $m_\pi=\SI{309(1)}{\mega\electronvolt}$ as orange and blue circles, respectively. The fits are obtained using different assumptions for the $a^2$ dependence. We describe cut-off effects with a combination of $\mathcal{O}(a^2)$ and $\mathcal{O}((a\bm{q})^2)$ effects (dashed line), or only one of the two (dash-dotted and dotted lines, respectively.)}
  	\label{fig:LSpacingDependence}
\end{figure}

The extrapolations in the pion mass and lattice spacing are shown in Figs.~\ref{fig:PionMassDependence} and~\ref{fig:LSpacingDependence}, respectively, for all values of $\bm{q}^2$ used in our simulations.
We observe that the dependence on both, $m_{\pi}^2$ and $a^2$, is weak, although it is important to mention that the continuum extrapolation is currently based on only two points, and adding an additional data point at a different lattice spacing would allow for a better quantification of the behavior in the continuum limit. We also include comparisons to different variations of the fit and observe that they are all consistent in their respective limits. Again, for detailed discussion on the remaining channels we refer to \cite{Kellermann:2026sgp}.

\section{Determination of the inclusive rate}
\label{sec:InclusiveRate}

\begin{figure}[tbp]
    \centering
    \includegraphics[width=.8\textwidth]{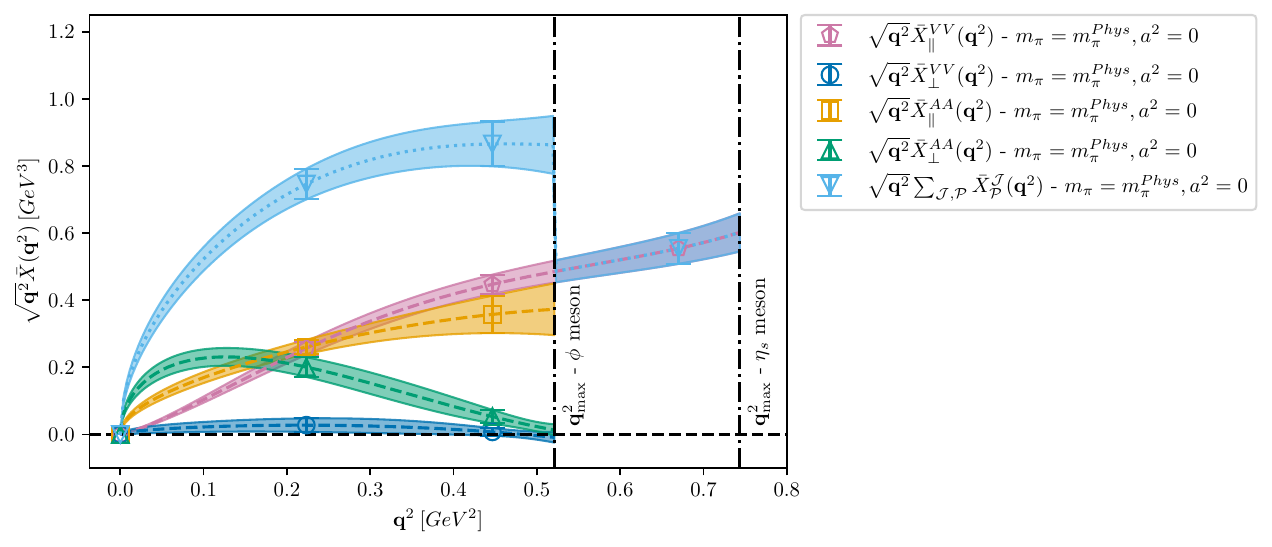}
    \caption{Differential decay rate $\sqrt{\bm{q}^2} \bar{X}(\bm{q}^2)$ constituting the integrand in \eqref{equ:IntegrandTotalRate}. We show the fit results to the individual channels $V_\mu^\dagger V_\mu$ and $A_\mu^\dagger A_\mu$ in the continuum and physical pion mass limits. The inverted triangles represent the sum over individual contributions.}
    \label{fig:IntegrandTotalRate}
\end{figure}

Repeating the analysis outlined above for all channels allows us to determine the total inclusive rate. In Fig.~\ref{fig:IntegrandTotalRate} we show the results for the integrand in~\eqref{equ:IntegrandTotalRate}.
Performing the final $\bm{q}^2$ integration and summing up the individual channels, the inclusive decay rate is determined as
$\Gamma/|V_{cs}|^2 = \nonsymerr{0.885(44)}{+0.028}{-0.038}\times10^{-13} \, \si{\giga\electronvolt}$, where the first error is  statistical from our fit to the data, combining the statistical noise of the data and our estimates for the $\sigma\to 0$ and $V\to\infty$ limits discussed above and in \cite{Kellermann:2025pzt}. The second error is the systematic error associated with the continuum and physical pion mass extrapolation, defined as the largest spread in central values between the different fit variations. 

This result is in good agreement with the determination presented in \cite{DeSantis:2025qbb}, $\Gamma/|V_{cs}|^2 = 0.853(46)(30)\times 10^{-13} \, \si{\giga\electronvolt}$, obtained using the HLT reconstruction approach \cite{Hansen:2019idp}. Comparison with experimental results from the BESIII collaboration \cite{BESIII:2021duu} and CLEO collaboration \cite{CLEO:2009uah} yield the following values for the CKM matrix element $|V_{cs}|$: $\nonsymerr{0.967(27)}{+0.022}{-0.015}$ and $\nonsymerr{0.983(40)}{+0.022}{-0.015}$, respectively, with the first error being the combined statistical error from theory and experiment, and the second error the systematic error for the chiral and continuum extrapolations. They are comparable to the PDG value \cite{ParticleDataGroup:2024cfk}, with a larger error budget from our determination.

Some caveats that need to be kept in mind with the current determination are that we do not include contributions from disconnected diagrams, unlike in \cite{DeSantis:2025qbb} where they have been included into the analysis, and final states including $\eta$ and $\eta'$ may affect the final results. Additionally, with our simulation parameters, the $\phi$ meson is stable and the finite-volume effects as well as the chiral extrapolation, may behave differently once the $\phi\to K\bar{K}$ decay channel opens up.

\section{Conclusions}
\label{sec:Conclusion}

We investigated the continuum and chiral extrapolations in the analysis of the inclusive semileptonic decays. We estimated systematics from the extrapolation by performing several fit ans\"atze and using their spread to estimate the error. Using these results and combining them with our previous findings we obtained a prediction for the total inclusive rate with all systematics taken into account.

Going forward, we plan to extend this project towards a determination of the Moments, {\it i.e.} hadron mass, $q^2$, and lepton energy Moments, as well as including the charm--to--light channel which is so far missing in our analysis. Finally, we are working on a paper for the inclusive semileptonic decay of the $B_s$ meson, which is complementary to the results obtained in \cite{DeSantis:2026iuu}, and should be published in the near future.

\section*{Acknowledgments}
The numerical calculations of the JLQCD collaboration were performed on SX-Aurora TSUBASA at the High Energy Accelerator Research Organization (KEK) under its Particle, Nuclear and Astrophysics Simulation Program, as well as on Fugaku through the HPCI System Research Project (Project IDs: hp220056 and hp230245). The works of S.H., R.K. and T.K. are supported in part by JSPS KAKENHI Grant Numbers 22H00138, 22K21347, 23K20846 and 25K01007, and by the Post-K and Fugaku supercomputer project through the Joint Institute for Computational Fundamental Science (JICFuS). T.K. is also supported by the U.S.-Japan Science and Technology Cooperation Program in High Energy Physics (Project ID: 2024-40-2). A.J. is supported by the Eric \& Wendy Schmidt Fund for Strategic Innovation (grant agreement SIF-2023-004).

\bibliographystyle{JHEP}

\providecommand{\href}[2]{#2}\begingroup\raggedright\endgroup

\end{document}